# How Mixture-of-Experts (MoE) Workloads Shape Reconfiguration Timing in Optical Interconnects

**Fangxiao Dong,[1,2] Tongyun Li,[1] Aakash Patel,[3] Robert Kleijnen,[3] Lingzhi Luo,[1,4] Joshua Klein,[3] James Myers,[2] Chen Li,[5] Hailing Liu,[5] Xin Zhang,[6] Ian White,[7] Richard Penty,[1] Keren Bergman,[8,*] and Qixiang Cheng[1,4,*]**

*[1]Department of Engineering, University of Cambridge, Cambridge CB3 0FA, UK*
*[2]imec, 20 Station Road, Cambridge CB1 2JD, UK*
*[3]imec, Kapeldreef 75, 3001 Leuven, Belgium*
*[4]GlitterinTech Limited, Xuzhou, China*
*[5]IEIT SYSTEMS (Beijing) Co., Ltd., Beijing 100095, China*
*[6]IEIT SYSTEMS Co., Ltd., Jinan 250101, China*
*[7]University of Bath, Bath BA2 7AY, UK*
*[8]Department of Electrical Engineering, Columbia University, New York, NY 10027, USA*
**bergman@ee.columbia.edu, qc223@cam.ac.uk*

## Abstract

Mixture-of-experts models dispatch token activations to selected experts across accelerators and combine their outputs. Optical circuits can redirect bandwidth as destinations change, but receiver and protocol recovery can delay valid payload after the path is ready. We argue that disruptive circuit changes within small decode batches are a poor default at high rates. At an effective payload rate of 400 Gb/s per GPU interface per direction and 90% reference payload duty, scale-out replays give median interruption budgets per charged circuit state of 38–139 ns in decode and 23–221 μs in prefill and training. At fixed traffic, schedule and duty, budgets scale inversely with payload rate, whereas recovery times need not shorten proportionally. High-rate experiments show fast switching and recovery of individual receiver functions. Yet for circuit scheduling at ≥100 Gb/s per wavelength or lane, the studies reviewed here do not establish the gap from the end of the last valid old-path payload to the start of the first valid new-path payload at the same live protocol endpoint. We propose reporting this gap and the time from command acceptance to that first valid payload alongside device switching time. In decode, holding circuits across batches when peers recur, aggregating transfers where latency permits or using packet fallback can limit interruptions. Prefill and training leave more room for reconfiguration. When dispatch identifies physical return endpoints in time, receiver preparation for combine can overlap expert computation. Evaluation under matched resources should measure time to first token, time per output token and training-step completion time.

## 1 Introduction

In a mixture-of-experts (MoE) model, a router selects a subset of experts for each token. Dispatch sends activation vectors to those experts, whose outputs are returned and combined. The parallel layout determines which graphics processing units (GPUs) participate in collectives such as reduce-scatter and all-gather, so connectivity for these collectives can be planned in advance. Expert selection depends on the input, so the destinations and volumes of dispatch and combine traffic can vary across layers and batches. When selected experts reside on other accelerators, the interconnect must deliver the data before dependent computation can proceed. We focus on dispatch and combine to examine how quickly valid payload must resume after optical reconfiguration. We study scale-up and scale-out expert communication within a data centre, with quantitative analysis centred on reconstructed scale-out decode dispatch traffic across 32 nodes. Prefill and training reconstructions provide additional cases for comparing interruption budgets.

Optical circuit switching (OCS) can adapt connectivity to this traffic [1]–[5]. Connection readiness depends on device switching, receiver and protocol recovery, and system-level control. Traffic aggregation, simultaneous connectivity and alternative paths can reduce how often circuits need to change. When a circuit changes, the workload and circuit schedule determine how much payload interruption can be tolerated. The time available for preparation depends on when the controller receives the information it needs and when the next transfer needs service. As Fig. 1a shows, assessing these constraints requires mapping expert selections to physical endpoints and byte counts and identifying when each transfer is needed.

Payload recovery requirements vary with the interconnect. Expert placement and parallelisation determine whether dispatch and combine traffic remains within a tightly coupled accelerator domain (scale-up) or crosses domain boundaries (scale-out). In NVIDIA’s NVL72-based reference design, NVLink connects multiple compute nodes in a rack to form a single scale-up domain, whereas InfiniBand or Ethernet can carry traffic between domains [6].

Device switching, receiver recovery and system-level control should be evaluated using the traffic and endpoint protocols at the target boundary and the time available to complete the transfer.

Optical adaptation already spans several architectural timescales. Flexfly steers bandwidth between Dragonfly router groups [7], and the fat-tree design in [8] uses silicon photonic switches to reconfigure links between its two lower tiers. Flex-SiPAC brings similar flexibility to distributed deep learning by co-designing wavelength allocation and collective communication [9]. Network simulations reveal how traffic fan-out affects the performance of reconfigurable topologies [10], and COUDER co-optimises topology and routing to accommodate traffic changes with infrequent reconfiguration [11]. ACTINA evaluates reconfigurable AI networks and shows that the benefit of changing connections during execution depends jointly on reconfiguration latency and bandwidth per GPU [12]. The value of faster switching therefore depends on the workload and available network resources.

TPU v4 and TopoOpt configure job-level or workload-level topologies [13], [14], while Opus and training-phase-aware OCS adapt at execution-phase boundaries [4], [15]. MixNet brings runtime reconfiguration into MoE training [3], and InfiniteHBD integrates switching with the transceiver [16]. Rapid reconfiguration can be less critical when large language model inference networks have higher link fan-out [5] or when packet switching handles unpredictable traffic alongside direct optical paths, as in xSwitch [17]. These approaches provide baselines for assessing when faster circuit reconfiguration improves application performance.

Receiver experiments explain why device switching time and complete reconfiguration time can differ. Clock-phase caching [18], equaliser-state reuse [19], distributed timing with transition filling [1], and clock-protocol co-design [20] reduce the work required before valid payload resumes. Their completion boundaries differ, so the reported numbers do not form a common ranking of switching speed. The question is therefore which receiver and protocol settings survive the intended source or path change, and how long any remaining recovery takes, as shown in Fig. 1b.

System-level control links these measurements to MoE demand. Expert placement defines the set of possible peers, routing and replica selection narrow that set to active destinations, and packing determines final byte counts. Combine can reuse dispatch routing metadata [21]. Once the selected replica and transport mapping identify the physical return sender and receiving port, the runtime can notify the controller while the expert is still computing. For example, the receiver could load that peer’s calibrated equaliser settings into inactive memory and select them when the return arrives. Such preparation is useful when it can coexist with current service and the settings remain valid until use.

To connect optical reconfiguration to MoE execution, we make three contributions.

1. We identify a measurement gap between optical switching and payload recovery. For optical circuit scheduling at rates of at least 100 Gb/s per wavelength or lane, the studies assessed in Section 2.4 do not establish the full interruption in valid payload delivery. This interruption runs from the end of the last valid payload on the old path to the start of the first valid payload on the new path, with both events measured at the same live protocol endpoint. We propose measuring this interruption and connection setup time with payload ready at the source and reporting both alongside device switching time.

2. We reconstruct scale-out expert traffic from MoE traces to quantify the interruption budget, the total added delay that would bring a circuit schedule to a reference payload duty. In phase replays at an effective payload rate of 400 Gb/s per GPU interface per direction and 90% reference payload duty, median budgets per charged circuit state are 38–139 ns in decode, more than two orders of magnitude below those in prefill and training. With traffic, schedule and duty fixed, the budget scales inversely with effective payload rate, while receiver and protocol recovery times need not shorten proportionally. We therefore argue that disruptive circuit changes within small decode batches are a poor default at high rates, and that prefill and training are better candidates for reconfiguration.

3. We examine when routing information from dispatch can guide receiver preparation for combine during expert computation. We identify what physical endpoint information the controller needs and when, what resources preparation requires, and how long receiver settings must remain valid. We propose three controlled measurements to test whether retaining receiver state shortens payload interruption, whether prepared settings are ready and valid when needed, and whether these mechanisms reduce application completion time.

Section 2 compares switching measurements and explains receiver recovery. Section 3 maps MoE traces to physical traffic and quantifies the interruption budget. Section 4 discusses aggregation, connectivity and compute constraints in scale-up and scale-out cases. Section 5 considers scheduling and system-level control, and Section 6 sets out three controlled measurements linking payload recovery to application performance.

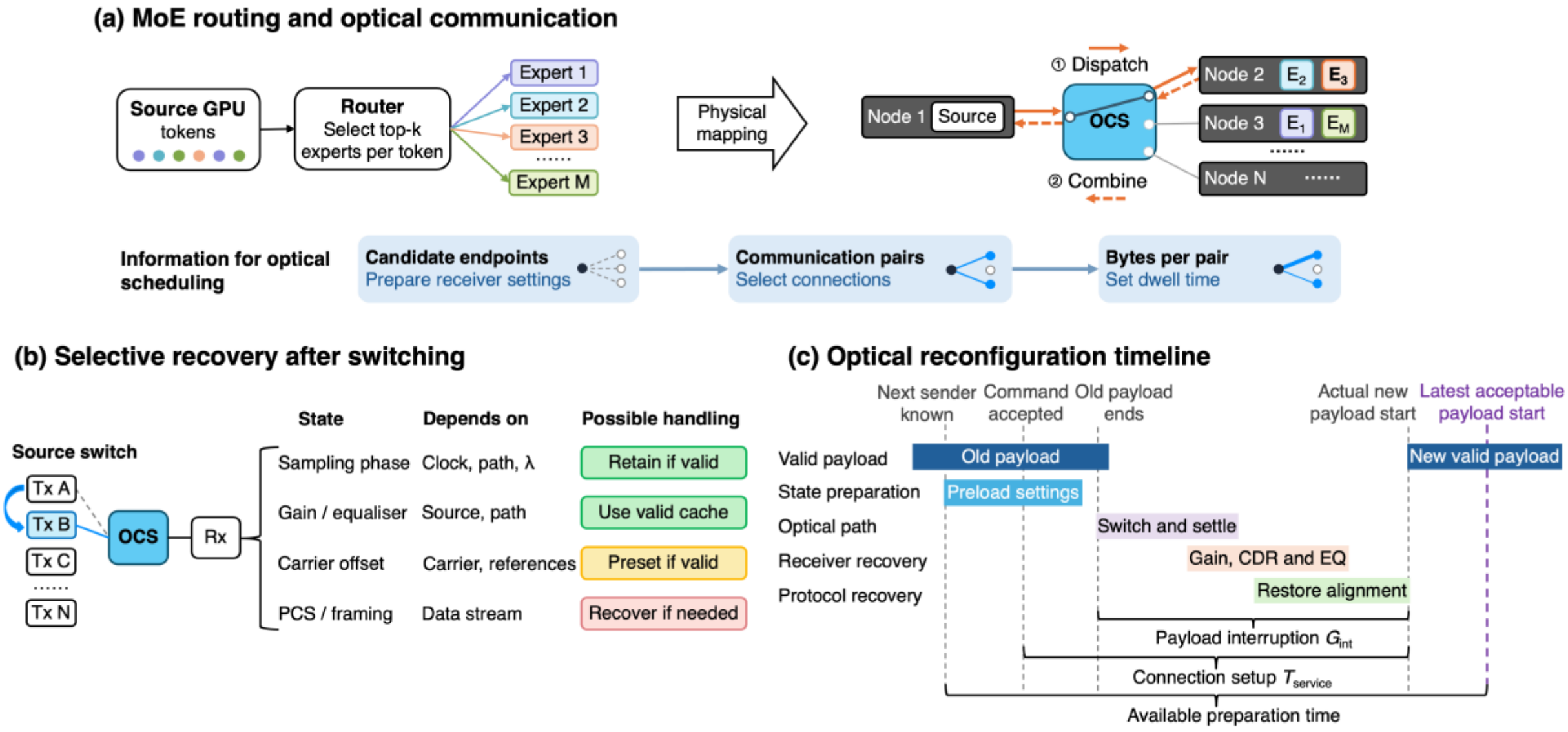

**Fig. 1** MoE routing, receiver state and link readiness. **a** Expert routing is mapped to physical endpoints. Information available at successive stages supports preparation, connection selection and dwell-time allocation. **b** Source switching can preserve or invalidate receiver and protocol settings, requiring different recovery actions (carrier offset applies to coherent receivers). **c** Example timing for a source change. Payload interruption $G_{int}$ is the gap between old and new valid payload at the same receiving boundary. Connection setup $T_{service}$ runs from command acceptance to the start of new valid payload. The latest acceptable start of new payload is derived from the downstream dependency and the time needed to deliver the remaining data. Receiver settings can be preloaded during old payload transmission, and recovery steps may overlap. EQ denotes equalisation.

# 2 Optical switching and link reconfiguration

Optical switching time describes how quickly the device or path changes. Complete link reconfiguration also includes any recovery needed before the receiver and protocol accept valid payload. Different source or path changes can require different recovery work. This section uses short-reach intensity modulation with direct detection (IM-DD), including 400GBASE-DR4 [22], as a link example relevant to scale-out networks. The same timing questions apply to proposed optical scale-up fabrics, but their protocols and endpoint behaviour must be measured separately.

## 2.1 Timing definitions and measurement boundaries

Four completion milestones should be distinguished: (1) optical path ready within the stated power, wavelength and crosstalk tolerances where applicable, (2) receiver and link state valid, (3) Physical Coding Sublayer (PCS), forward error correction (FEC) and framing state valid, and (4) first valid payload. They need not occur serially because relevant state may survive a transition, recovery processes may overlap, and some functions may be absent from a particular implementation.

Figure 1c distinguishes two intervals for timing the connection change. The payload interruption time, $G_{int}$, runs from the end of the last valid payload on the old path to the beginning of the first valid payload on the new path, at the same receiving observation boundary. The connection setup time, $T_{service}$, runs from acceptance of the reconfiguration command to that first valid payload. $G_{int}$ is the raw interval at the declared receiving boundary and can include the ordinary spacing between payload units. Service time lost to reconfiguration is assessed against a matched no-switch reference, with the same offered traffic and no source or path change. $T_{service}$ determines whether a commanded connection can deliver service in time. In the example shown, the command is accepted while old payload is still being delivered, so $T_{service}$ starts before $G_{int}$. Device response, configured guard time, receiver lock and endpoint activation are comparable only when their measurement events match.

When affected links stop carrying old payload together, the last link to resume valid payload sets the common interruption. Independently scheduled planes need separate timing accounts. Measurements should have payload ready at the sources so that an empty queue is not charged as recovery. Fixed PCS and FEC pipeline delay leaves the measured payload gap unchanged if it delays both payload events by the same amount at the same observation boundary. Resynchronisation or discarded data can delay the first valid payload. Report loss separately, including any loss that occurs after payload resumes. The validity criterion should name accepted bytes, decoded codewords or checked frames, and sustained correctness should accompany the first successful payload event.

## 2.2 Receiver and protocol state retention

Clock timing, gain, equalisation, framing and lane alignment depend on the source, path and implementation [22]. A connectivity change can leave some of these settings usable while invalidating others, as shown in Fig. 1b. A path loss step can require gain and offset to settle again. In an AC-coupled front end, the preceding burst and idle interval can also affect the baseline [23], [24]. Coherent receivers add carrier and polarisation requirements. The design task is to determine which required settings remain within their measured operating tolerance after the intended transition, and which need recovery. Continued validity depends on the physical change, calibration age and environment.

For a 4.6 nm wavelength step over 100 m, dispersion predicts a sampling shift of 7.6 ps in standard single-mode fibre. The measured group delay gives about 0.9 ps in hollow-core fibre, within the measured sampling tolerance of ±3.7 ps at 51.2 GBd with on–off keying. The receiver retained its initial sampling phase across the wavelength switch in this test [25]. At a fixed tolerance in unit intervals, allowable timing error decreases with symbol rate. One unit interval is 18.8 ps at 53.125 GBd and 9.4 ps at 106.25 GBd. Adding lanes can increase endpoint capacity without changing the symbol rate of each lane. Physical settling and the observations needed for recovery need not scale in the same way with data rate.

Retained settings also have a lifetime. In an experiment on clock phase caching, temperature drift changed the retained phase and determined the required refresh rate [18]. A system must determine how long its calibration remains usable under the intended environmental conditions. The time since the last payload need not equal the calibration age, because refresh or another intervening source may alter the setting. Hollow-core fibre reduces thermal timing drift. Across a 4 K change, a switched 25.6 Gb/s hollow-core fibre link maintained sub-625 ps clock and data recovery (CDR) locking without phase tracking [26]. Fibre choice therefore affects cached timing validity as well as loss and latency. Hollow-core fibre’s deployment and optical-power costs must still be weighed against the recovery it avoids.

## 2.3 Recovery processes and transmission interruption

A recovery task lengthens the payload gap when it remains unfinished after old-path payload stops and delays the next valid payload. Preparation completed while the old path still carries traffic does not add to that interruption. Device actuation, coefficient loading and timing acquisition may overlap, so the remaining critical path determines when payload resumes. This timing account does not presume a serial restart of clock recovery, equalisation, PCS and FEC after every change. Controlled evidence comes from the same 10.3125 Gb/s link switched by a semiconductor optical amplifier (SOA) [1]. Recovery was about 970 ns without distributed timing, within 6.206 ns with distributed timing for unfilled inter-packet gaps below 450 ns, and 3.1 ns when inserted pulse transitions kept CDR engaged. The receiver began losing lock beyond 500 ns without filling. This is a condition on unfilled inter-packet gaps, not a general bound on the time between optical reconfigurations.

Other systems show that the required state and completion boundary are architectural choices. RotorNet disables CDR in the commercial optical module at 25 Gb/s [27]. Sirius [2] combines cached CDR and equaliser parameters with a 3.84 ns guard-and-preamble interval in its 50 Gb/s four-level pulse-amplitude modulation (PAM4) evaluation, which uses offline receiver processing [28]. Sirius demonstrates real-time operation separately at 25 Gb/s. Clock-protocol co-design reduces reported 25 Gb/s switched-Ethernet recovery from approximately 2.7 μs to 440 ns [20], using an adapted packet protocol. These mechanisms reduce recovery by preserving state, supplying it externally or avoiding its acquisition, under the timing and protocol conditions of each experiment.

When a transfer has only tens of nanoseconds of interruption budget, a fast optical device must be paired with endpoint continuity or rapid recovery. In MixNet, commodity endpoints took about 5.7 s from OCS completion to network interface card (NIC) activation [3]. Clock, equalisation, lane alignment and codeword framing must each be addressed for the intended link. For example, the Optical Compute Interconnect (OCI) 200G line-interface specification maps a 212.5 Gb/s encoded stream across four wavelengths, each carrying a 53.125 GBd non-return-to-zero (NRZ) signal, and specifies hardware deskew [29]. A source transition must preserve or restore the state of that whole service interface. Link-establishment timers should be charged only when the transition actually triggers re-establishment. In 400GBASE-R, alignment-marker groups recur every 104.9 μs, as calculated in Supplementary Note 3 from the parameters in [22]. If a transition loses lane alignment and recovery requires a fresh marker, the wait depends on the phase of the marker cycle and the receiver’s acquisition procedure.

Coordinated burst framing provides one design option. The switched burst link in [30] uses training and a start delimiter for bit and frame synchronisation at 12.5 and 20 Gb/s. An aggregate port rate alone cannot determine that behaviour.

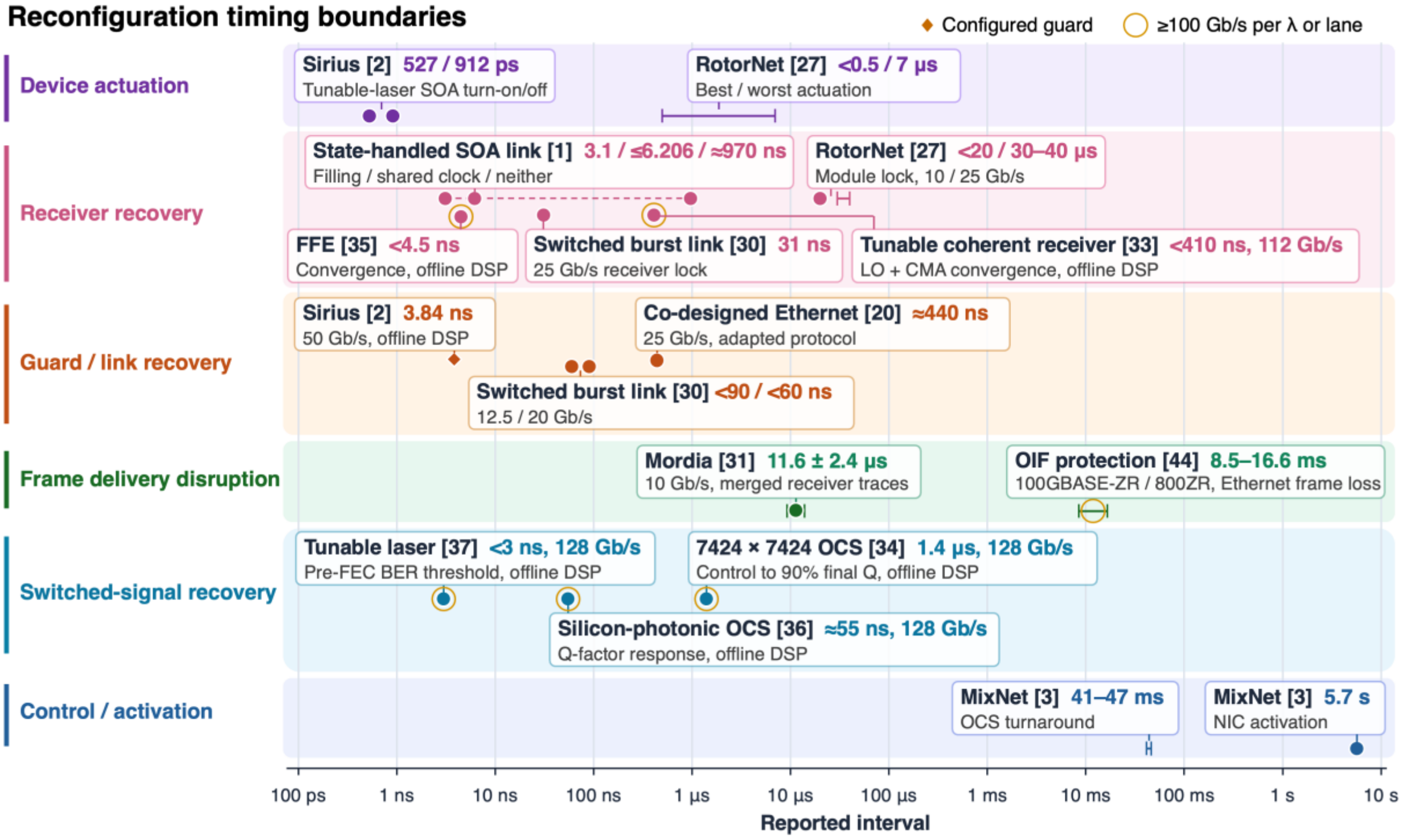

**Fig. 2** Reported reconfiguration intervals grouped by measurement boundary. The figure shows selected measurements and scheduled intervals from switching and protection experiments and supporting component tests. Table I additionally records stand-alone burst tests, training lengths such as the 0.36 ns equivalent in [19], and aggregate packet loss. Gold rings indicate rates of at least 100 Gb/s per wavelength or lane, and the diamond denotes the configured Sirius guard. The dashed line joins three operating modes of the same SOA link. MixNet’s approximately 5.7 s interval runs from OCS completion to NIC activation. The Mordia gap is inferred from merged receiver traces and shown as mean ± one standard deviation. The Optical Internetworking Forum (OIF) range spans configuration means for frame-loss duration in protection switching. For circuit changes used to schedule traffic, the plotted results at ≥100 Gb/s per wavelength or lane do not resolve both valid-payload boundaries at the same live protocol endpoint. Table I defines the abbreviations, and Table S4 specifies the timing boundaries.

## 2.4 Experimental evidence at high data rates

Figure 2 illustrates the timing boundaries with selected reported intervals, while Table I records the broader experimental context [1]–[3], [19], [20], [23], [27], [30]–[37]. At 10 Gb/s, Mordia estimates the frame delivery gap from missing sequence numbers in traces merged across receiving hosts [31]. The switched burst link verifies its scheduled reconfiguration interval at 12.5 and 20 Gb/s using field-programmable gate array (FPGA) bit and frame synchronisation and bit-error testing [30].

High-rate IM-DD experiments cover complementary parts of the link reconfiguration process. Equaliser state caching has been demonstrated at 112 Gb/s per wavelength, where the reported 0.36 ns corresponds to additional training in a wavelength-offset test [19]. At 50 GBd PAM4, the receiver’s feed-forward equaliser converged in under 4.5 ns with transmitter-specific coefficients [35]. Both studies evaluated these intervals with offline processing. A real-time dual-mode receiver supports 100 Gb/s PAM4 and reports reset, amplitude settling and phase locking as distinct acquisition stages [23]. Related passive optical network (PON) results further demonstrate per-source state reuse and fast burst settling [24], [38], [39], but their framing and link budgets differ from intra-data-centre OCS. A 2 × 2 SOA switch has carried 100 Gb/s per lane from two transmitters to one receiver, with adaptive slot allocation assessed from Ethernet packet loss counts [40]. Its device switching times come from a separate 25 Gb/s test. More recent 100 Gb/s-per-lane demonstrations likewise report packet loss alongside system latency or component timings [41], [42].

Coherent experiments demonstrate real-time 100 Gb/s burst reception [32], [43]. The FPGA experiment in [43] emulates two upstream sources with delayed copies of one waveform. Offline results include a worst-case receiver reconfiguration time, combining local oscillator switching and equaliser convergence, of less than 410 ns at 112

Gb/s [33], 1.4 μs from control initiation to 90% of final Q-factor in a 7424 × 7424 OCS [34], and about 55 ns of Q-factor response to simultaneous port and wavelength switching at 128 Gb/s [36]. In a back-to-back test at 128 Gb/s gross, the pre-FEC bit error ratio exceeded the FEC threshold for less than 3 ns during transmitter wavelength switching with a frozen equaliser [37]. These offline measurements end at receiver convergence or a signal-quality criterion. Feedback and pipeline delays can constrain iterative adaptation in real-time hardware [43].

Reference [44] reports frame-loss durations at the receiving tester during optical protection switching with an unchanged transmitter. The 100GBASE-ZR and 800ZR test configurations used full-rate Ethernet traffic. Configuration means ranged from 8.5 to 16.6 ms, exceeding the reported switch actuation times. For circuit changes used to schedule data-centre traffic at ≥100 Gb/s per wavelength or lane, the assessed studies do not resolve both valid-payload boundaries at the same live protocol endpoint. Recording device and receiver events on that timeline would also show which recovery work remains after old-path service ends.

**Table I Evidence boundaries for usable optical reconfiguration**

| Study and data rate | Physical transition | Receiver and processing | Reported metric or interval | Measurement boundary |
| --- | --- | --- | --- | --- |
| Mordia [31]<br>10 Gb/s | WSS reroute to a new receiver | Live NICs with acquisition included | ≈11.6 μs mean | Frame delivery gap from merged receiver traces |
| State-handled SOA link [1]<br>10.3125 Gb/s | SOA-routed source change | No distributed timing, distributed timing alone, distributed timing with transition filling | ≈970, ≤6.206, 3.1 ns in separate modes | Receiver/link recovery under each stated policy |
| RotorNet [27]<br>10 / 25 Gb/s | Rotor selects a new source | Commercial optical module. Module CDR disabled at 25 Gb/s | Device and link intervals | Rotor actuation or module locking under an emulated switch event |
| Switched burst link [30]<br>12.5 / 20 Gb/s | 2 × 2 silicon-photonic path change | Burst receiver (31 ns lock at 25 Gb/s) plus FPGA bit/frame synchronisation | <90 / <60 ns | Scheduled interval between test payloads, verified by frame synchronisation and BER testing |
| Co-designed Ethernet [20]<br>25 Gb/s | SOA-switched link change | Dynamic transmitter clock adjustment and adapted optical-packet protocol | ≈440 ns recovery | Source-defined protocol/link recovery |
| Sirius [2]<br>50 Gb/s PAM4 | Scheduled wavelength/source change | Cached CDR and equaliser. Offline DSP at 50 Gb/s [28]. Separate live 25 Gb/s test | 3.84 ns guard-and-preamble interval | Configured interval covering wavelength tuning and the cell preamble |
| MixNet [3]<br>100 Gb/s NIC link | Runtime OCS connection change | Commodity transceiver and NIC reactivation | Endpoint activation | NIC boundary. Rate is not per wavelength |
| Equaliser caching [19]<br>112 Gb/s PAM4 | Switch-selected source change in the testbed. Separate wavelength-offset test | Cached equaliser coefficients, offline DSP | 20 extra training symbols (≈0.36 ns) in the offset test | Equaliser-state adaptation under wavelength offset |
| Transmitter-aware FFE [35]<br>100 Gb/s gross PAM4 | OCS change between transmitters | Controller-supplied FFE coefficients, offline DSP | <4.5 ns convergence | Receiver FFE convergence in captured waveforms |
| Dual-mode burst receiver [23]<br>100 Gb/s PAM4 | Burst arrival, no independent-source OCS change | Real-time integrated receiver with preloaded FFE | 25.6 ns reset pulse. 6.4 ns amplitude settling and 9.6 ns phase lock in the reported PAM4 condition | Receiver acquisition without fabric transition |
| Adaptive slot allocation [40]<br>100 Gb/s | TX0 and TX1 serve the same RX through a 2 × 2 SOA switch | FPGA Ethernet traffic generation and packet counting | SOA rise <4 ns and fall 5.86 ns in a separate 25 Gb/s PRBS test | Device transition. At 100 Gb/s, packet loss is calculated from transmitted and received packet counts |
| Coherent burst receiver [32]<br>100 Gb/s PDM-DQPSK | Tunable-transmitter bursts, without an independent-source OCS transition | Real-time coherent burst DSP | 120 ns tested guard, with 10–20 ns inferred DSP convergence | BER comparison at two guard settings with wavelength bursts from one tunable transmitter |
| Coherent burst receiver [43]<br>100 Gb/s DP-QPSK | Interleaved bursts from a single transmitter split into two paths | Real-time FPGA DSP with pre-initialised equaliser coefficients | 16 ns configured training header | Burst reception assessed by bit error ratio and sensitivity |
| Tunable coherent receiver [33]<br>112 Gb/s DP-QPSK | Local oscillator retuning across WDM channels | Offline MATLAB DSP with known transmitter clock and external burst timing | <410 ns LO switching plus CMA convergence | LO switching start to CMA convergence, evaluated offline |
| 7424 × 7424 OCS [34]<br>128 Gb/s DP-QPSK | OCS path and wavelength change | Burst-mode coherent receiver with captured waveforms and offline DSP | 1.4 μs control-to-Q recovery | Start of control to 90% of final Q-factor, evaluated offline |

| Study and data rate | Physical transition | Receiver and processing | Reported metric or interval | Measurement boundary |
| --- | --- | --- | --- | --- |
| Silicon-photonic OCS [36]<br>128 Gb/s DP-QPSK | Silicon-photonic OCS transition | Captured waveform, offline DSP, fixed LO and trained settings | ≈55 ns response | Q-factor response to simultaneous port and wavelength switching, evaluated offline |
| Tunable laser [37]<br>128 Gb/s gross DP-QPSK | Back-to-back transmitter wavelength change | Coherent receiver with one LO per wavelength, offline DSP | Pre-FEC BER above threshold for <3 ns with a frozen equaliser<br>≈3.5 ns header duration for per-slot channel estimation | Pre-FEC BER threshold accumulated over about 3000 slots, not live payload |
| OIF protection [44]<br>100GBASE-ZR / 800ZR | Primary/backup path change with unchanged transmitter | Coherent pluggables in an Ethernet tester | Mean frame-loss duration: 11.9–16.6 ms at 100G and 8.5–12.8 ms at 800G | Frame-loss duration at the receiving tester per path change |

Listed rates are per wavelength unless marked as NIC link rates. The table retains the reported metrics and identifies the events that bound each timing result. Supplementary Note 2 details the measurement boundaries. Abbreviations: BER (bit error ratio), CMA (constant modulus algorithm), DP-QPSK (dual-polarisation quadrature phase-shift keying), DSP (digital signal processing), FFE (feed-forward equaliser), LO (local oscillator), PDM-DQPSK (polarisation-division-multiplexed differential quadrature phase-shift keying), PRBS (pseudo-random binary sequence), RX (receiver), TX (transmitter), WDM (wavelength-division multiplexing), WSS (wavelength-selective switch).

# 3 MoE traffic traces and reconfiguration requirements

MoE traces can define network requirements only after expert selections are converted into physical traffic. Active transmission time sets the scale of the interruption budget, while timestamps and execution dependencies determine when the new connection must be ready. The declared boundary must also distinguish traffic within a scale-up domain from traffic crossing between domains over the scale-out network.

## 3.1 Physical traffic reconstruction from MoE traces

The same expert-selection trace can produce different network demands under different source assignments, expert placements, replicas, locality rules and message-packing policies. Attention parallelism can change which GPUs hold the tokens at dispatch. For example, with tensor and sequence parallelism, a reduce-scatter after attention can distribute complete token vectors across GPUs before routing. An all-gather after combine can reassemble the token shards if the next layer requires the full sequence. At a scale-up boundary, the relevant endpoints may be individual GPUs, whereas at a scale-out boundary, they may be server NICs or aggregated domain interfaces after local forwarding and deduplication. The declared boundary determines which traffic is counted, leaving open how optical connections are assigned to serve it. Transport mapping can change traffic volume substantially. For example, some DeepEP transport paths send a single token copy per destination rank [21]. Node-limited routing and hierarchical all-to-all further separate expert fan-out from physical traffic [45], [46]. A scale-out study should count the traffic remaining after local communication and aggregation. A scale-up study should retain the GPU-to-GPU transfers relevant within its domain. Neither requirement follows directly from logical expert selections alone.

Routing and replica selection identify active pairs within the peer set allowed by placement, and packing determines the byte count for each pair. As Fig. 1a shows, the controller can use these inputs in turn to prepare candidate resources, select connections and set transmission durations. A placement change requires a new traffic mapping, but does not by itself invalidate a physical receiver setting.

The public traces provide expert selections without deployed source ranks, placement, transported messages or synchronised runtime timestamps [47], [48]. Our 32-node reconstruction shown in Fig. 3a therefore quantifies an assumed scenario rather than a measured production workload. To derive network requirements, a trace should record the physical source and destination at the declared boundary, byte count, whether the transfer is dispatch or combine, how data are aggregated and timestamps tied to execution dependencies. These determine service demand, connection recurrence and preparation time.

## 3.2 Traffic aggregation and connection reuse

Aggregating more tokens can involve more physical pairs while increasing the bytes served on each connection. The scheduling problem consequently depends both on which peers must be reached and on the unequal load across them. These effects should be studied on physical traffic after locality and packing. Constructed token windows can illustrate such relationships, but their sample counts do not determine a batch duration or simultaneous arrival pattern in a running MoE system.

Under unrestricted directed bipartite pairing, communicating pairs can be decomposed into matchings so that each state uses each source and destination at most once. Allowing more simultaneous peers can reduce the required state count. This standard connectivity argument does not determine a completion time, because unequal loads determine how long the states must remain active. Shared ports, wavelength continuity and path conflicts can require more states than an unrestricted matching model. Once every endpoint needs nearly every peer, available simultaneous connectivity becomes more important than how sparse the traffic matrix is.

The idle time between consecutive transfers on each physical pair is relevant to retained receiver state. It must be recorded together with the last calibration or refresh and any intervening source changes. A pair can return soon after its last use but find that another connection disturbed its settings. A rarely used pair can remain inexpensive if a shared reference preserves the required state. Measurements should therefore report both the fraction of transfers that find valid settings and the resources spent maintaining them. Expert popularity or the number of communicating pairs cannot replace timestamped physical-pair logs, which are needed to compare return times with receiver-setting lifetimes. Section 6 identifies the corresponding controlled measurements.

## 3.3 Reconfiguration overhead and link readiness

Evaluating dynamic optical service requires four checks. The fabric must connect the required peers and provide enough useful transmission to justify the interruption. Control and link recovery must finish before service is needed, and residual traffic must allow the operation to finish on time. Application benefit then requires comparison with a capable alternative under matched resources. Traffic volume and effective payload rate must refer to the same endpoint boundary.

As Fig. 1c shows, the preparation interval begins when the information required for a control action becomes available and ends at the deadline for receiving the first valid payload. The remaining control delay includes the resource decision, command delivery and coordination up to command acceptance, when $T_{\text{service}}$ begins. The connection is ready on time only if the remaining control delay plus $T_{\text{service}}$ fits within the preparation interval:

$$\text{remaining control delay} + T_{\text{service}} \leq \text{preparation interval} \tag{1}$$

Equation (1) is a necessary readiness condition. It applies once the information required for an action is available and while the placement, traffic and receiver assumptions remain valid. Router execution or expert computation provides preparation time only after it reveals information sufficient for that action. The receiving deadline follows from required completion, allowing time for the remaining bytes and dependent computation.

Forward routing depends on current hidden states, whereas later communication can reuse existing metadata. DeepEP combine consumes a dispatch routing handle [21], and MixNet reports subsequent all-to-all matrices identical to or transposes of the first [3]. Sirius selects cached receiver phase using the scheduled next sender [2]. These precedents show that advance information can already guide connection and receiver preparation. For MoE, a common-clock trace is needed to relate this lookahead to metadata arrival, source readiness and state lifetime under streaming and overlap.

Source data readiness is a separate dependency. Acquisition that requires a signal from the new source can overlap expert computation only when that signal can be sent and the receiver can accept it. The application trace must identify both times. If output is late, the observed command-to-payload interval includes source wait, which should be reported separately from recovery. First-payload readiness also needs to leave enough time to deliver the remaining bytes before the dependent computation.

The interruption budget depends on physical traffic, effective rate, simultaneous connectivity and packet fallback. For a given schedule, a reference payload duty sets the scale of the interruption budget relative to active transmission time. The budget quantifies the added delay that would bring the schedule to that duty, counting only time that blocks scheduled transmission. A performance crossover compares optical and packet-switched designs under specified workload and resource assumptions [5]. Neither by itself establishes an application timing limit, which depends on completion deadlines and execution dependencies.

## 3.4 Sensitivity of interruption budgets

Figure 3a shows the optical endpoint layout and circuit schedule for a reconstructed 128-token decode window from layer 30. The window averages 0.5 tokens per rank across 256 ranks on 32 nodes. Each rank holds one expert.

Each node aggregates eight ranks into one optical endpoint with independent incoming and outgoing capacity and at most one peer per direction per state. Each state is therefore a directed bipartite matching whose connections need not be reciprocal. In state 9, node 12 sends to node 4 while receiving from node 13. The model treats all records as ready and assumes no additional internal path or wavelength conflicts. Retaining at least 95% of crossing bytes selects 949 records, approximately 7.0 MB. Each selected expert contributes a 7408 B dispatch record before wire-protocol overhead [21], without node-level deduplication. A feasible 19-state schedule attains the 67-record endpoint bottleneck and gives 9.9 μs of concurrent service at an effective 400 Gb/s per endpoint direction. Each state lasts as long as its longest transfer. Endpoints transmit in parallel, so this is not the time to send all 7.0 MB through one link. Node deduplication or additional fabric constraints require a new matrix or schedule.

We use 90% payload duty as a reference, close to the 89% duty reported for Mordia [31]. Payload duty is the fraction of the matching schedule spent in transmission states. The selected records use 44.3% of aggregate transmit payload capacity during active states, equivalent to 39.8% across the full calendar at 90% duty. At 90% duty, the budget for overhead outside the transmission states is one ninth of their duration. The resulting budget of about 1.1 μs covers exposed initial setup and any added service delay at the 18 subsequent state changes, or an average of 58 ns for each of the 19 charges. Using the full budget extends the schedule for the selected records from 9.9 μs of active transmission to about 11.0 μs. If the first state is ready before the window, the same total gives about 61 ns per subsequent change on average. For comparison, the same case allows about 131 ns per charge at 80% duty and 27.5 ns at 95%. Source reassignment can also change the bottleneck load and required states without changing the expert selections.

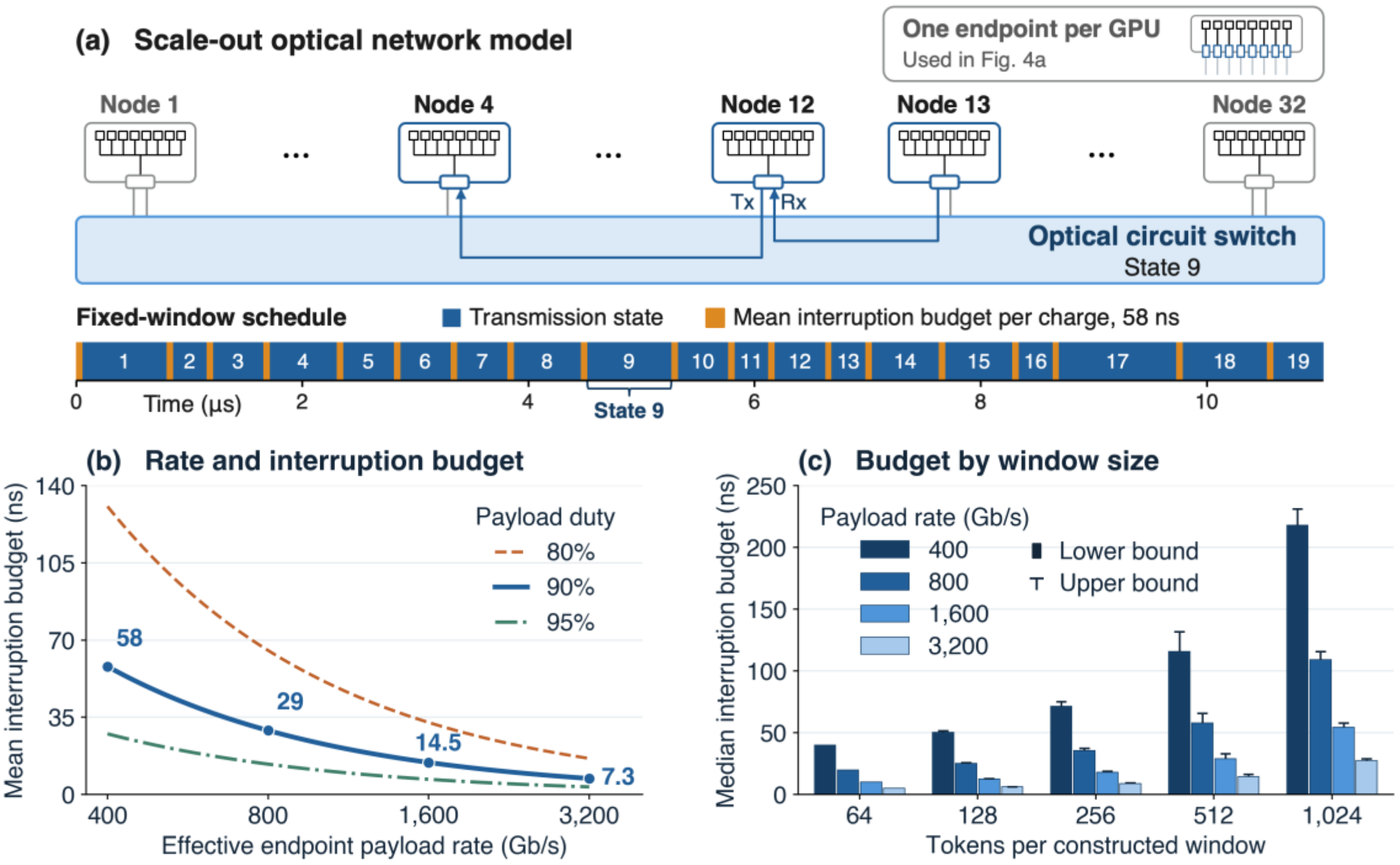

**Fig. 3** Optical network model and interruption budgets for reconstructed scale-out decode. **a** The fixed 128-token decode window uses 32 nodes, each with eight GPUs sharing one optical endpoint. The timeline shows the 19-state schedule at 400 Gb/s per endpoint direction. The highlighted circuits correspond to state 9 on the timeline. Orange intervals show the mean budget of 58 ns per charge at 90% payload duty. The inset shows the per-GPU layout used in Fig. 4a. **b** Mean budget per charge versus effective payload rate at payload duties of 80%, 90% and 95% for the same 128-token window, counting initial setup and 18 state changes. **c** Bars and caps show median lower and upper budget bounds, respectively, across 58 windows per size at 90% payload duty. The bounds use each window’s minimum state count. Their separation reflects unresolved schedule optimisation.

With the transfer, schedule and payload duty fixed, the total interruption budget scales inversely with the effective payload rate. At 90% payload duty, Fig. 3b gives a mean budget per charge of about 58 ns at 400 Gb/s, 29 ns at 800 Gb/s, 14.5 ns at 1.6 Tb/s and 7.3 ns at 3.2 Tb/s. Each rate is an assumed effective payload rate per endpoint direction, which may be carried by several wavelengths or lanes switched together as one endpoint. Physical settling and protocol recovery need not accelerate similarly. The mismatch motivates preserving valid state and completing preparation before the transfer, wherever the hardware permits.

Figure 3c compares five window sizes, with one constructed decode window per MoE layer across 58 layers at each size. The analysis uses the same 32-node mapping rules and 95% crossing-byte selection target. At a fixed rate, the median service-time lower bound set by the busiest endpoint grows by a factor of 9.8 from 64 to 1024 tokens, while the median minimum number of states rises from 16 to 28. The greater transmission time per state allows more interruption at the same payload duty. At 90% duty, the median bounds for 1024 tokens at 3.2 Tb/s are about 27–29 ns, compared with about 40 ns for 64 tokens at 400 Gb/s. For 128 tokens at 400 Gb/s, the median bounds are about 50–52 ns, compared with 58 ns for the fixed window in Fig. 3a.

A separate reconstruction compares one optical endpoint per rank with one shared endpoint per node across all 58 MoE layers in the trace. Both layouts serve the same cross-node records at an aggregate effective payload rate of 3.2 Tb/s per node per direction and a reference payload duty of 90%. Sharing lowers the median interruption budget per charge from 16.5 to 4.8 ns at 0.5 tokens per rank but raises it from 283.8 to 820.4 ns at 128 tokens per rank. The budget falls in every reconstructed window at the lighter load and rises in every window at the heavier load. Sharing shortens active transmission at both loads, reducing the total interruption budget. The median state count rises at the lighter load, whereas at the heavier load it falls enough to raise the budget per charge. Table S2 reports the full comparison.

Byte coverage also differs from operation completion. In the fixed 128-token example, the selected traffic covers about 95% of crossing bytes but only about 86% of the full bottleneck work. The omitted records increase the bottleneck load from 67 to 78 records. Table S3 shows that removing the overhead of the 18 state changes while retaining initial setup reduces the time to complete all cross-node transfers from 11.0 to 10.0 μs with an independent 100 Gb/s packet path. Completion is unchanged in the independent 50 Gb/s and shared-capacity cases. Supplementary Note 1 describes the reconstruction and both comparisons.

## 3.5 Optical reconfiguration timing in decode, prefill and training

Figure 4 shows interruption budgets and the time from routing completion to communication start across decode, prefill and training. The inference replays use recorded expert selections for DeepSeek-R1-AWQ, Kimi-K2-Thinking and Qwen3-235B [48]. The expert-parallel group sizes follow the reported DeepSeek-V3/R1 serving configuration, with expert parallelism across 144 GPUs (EP144) for decode and EP32 for prefill [49]. DeepSeek-V3 was trained on a 2048-GPU cluster with EP64 groups spanning eight nodes [45]. We reconstruct expert transfers within one group of this size, using the published FLAME-MoE routing traces [50] and expert selections generated by running the released OLMoE-1B-7B checkpoint [51]. Each reconstructed call serves one microbatch of 61, 8192 or 4096 tokens per GPU in decode, prefill or training, respectively. All records are assumed ready at schedule start. The fixed window in Fig. 3a shares one optical endpoint across eight GPUs per node. Figure 4a uses one endpoint per GPU interface, as shown in the inset of Fig. 3a. At an effective payload rate of 400 Gb/s per endpoint per direction, these layouts provide 0.4 and 3.2 Tb/s per node per direction, respectively. Table S2 compares the layouts with the aggregate node rate and cross-node records held fixed.

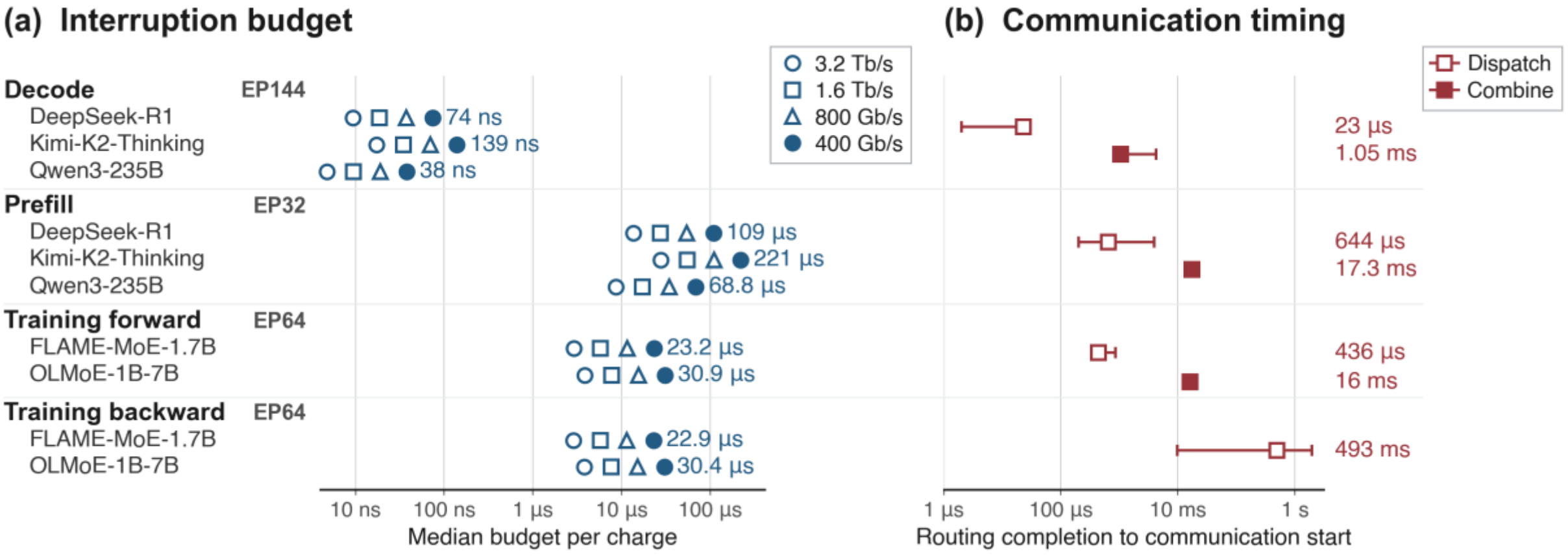

**Fig. 4** Interruption budgets and communication timing across MoE phases. **a** Median across calls of the mean interruption budget per charged circuit state at the 90% payload duty used in Fig. 3. Decode uses three routed-expert slots per GPU, and prefill adds replica slots equal to 12.5% of each model’s routed experts. **b** Medians and observed ranges of the interval from routing completion to communication start in GPU profiles separate from the replays in **a**. EP labels apply to **a**, whereas in **b** the decode profile uses EP128 [52] and training backward uses the ATLAHS run [53]. Supplementary Note 5 describes the replays and timing extraction.

At an effective payload rate of 400 Gb/s per GPU interface per direction and a reference payload duty of 90%, the phase configurations in Fig. 4a yield median interruption budgets per charged state of 38–139 ns in decode and 23–221 μs in prefill and training. The smallest prefill or training median is more than 100 times the largest decode median. Decode sends a small batch through many direct GPU-to-GPU circuit states. Prefill and training carry larger transfers, forward one copy of each token per remote destination node and use fewer states. Across 136 charges, the median total interruption budgets in decode are about 5–19 μs per call. Offline analysis of a switched 50 GBd PAM4 link showed that transmitter-specific coefficients shortened equaliser convergence from 64–95 ns, on the scale of the per-charge decode budgets, to under 4.5 ns [35]. If a circuit change blocks scheduled payload while a 400GBASE-R receiver waits for a fresh alignment marker, a single wait approaching the 104.9 μs marker period would exceed the per-call totals. Disruptive circuit changes are therefore difficult to accommodate within small decode batches at high rates. Longer active transmission can itself increase the budget, so Section 4.1 considers completion time separately.

We separately tested the cost of fixing the connection order before routing. Each GPU sent data to every remote node in the DeepSeek-R1 prefill and FLAME-MoE training-forward replays. Compared with schedules built from each call’s traffic matrix, a preset rotation increased median active dispatch time by less than 2% in both cases. In R1 decode, most remote peers were also active, and the increase was 83%. The longest concurrent transfer sets each state’s duration, so the cost of a preset rotation depends on how bytes are distributed across connections. For the tested prefill and training-forward calls, the connection order can be planned in advance and the state durations set from the actual byte counts.

The DeepSeek profiles in Fig. 4b use simulated balanced routing and show median intervals from routing completion to dispatch of 23 μs for EP128 decode and several hundred microseconds for prefill and training forward [52]. The short decode interval and the cost of a preset rotation motivate retaining receiver state, as discussed in Section 2.2, and selecting connections once routing is complete. For prefill and training forward, the median interval from routing completion to combine start is 16–17 ms. Once the physical return endpoints are known, receiver preparation can overlap expert computation.

Backward expert transfers reuse the forward expert selections. In the independently profiled ATLAHS Megatron MoE 8×13B run with four pipeline stages [53], the median interval from forward routing to backward dispatch is about 0.5 s. The stage medians range from about 0.1 s at the last stage to about 1 s at the first. The controller can use the timing of each stage to reserve ports and prepare receiver settings close to when they are needed, as discussed in Section 5.2. Advance preparation reduces interruption to the extent that it moves work out of the interval that blocks valid payload. The test proposed in Section 6 measures this added gap at the same live receiver against a matched no-switch reference.

# 4 System performance implications of reconfiguration

Shorter interruption is one way to serve smaller or shorter-lived transfers. Aggregation, placement and additional simultaneous connectivity can also change the circuit schedule, and static connectivity or packet fallback can serve some traffic without circuit changes. When successive decode batches reuse the same physical peers, holding their circuits across batches can avoid some reconfigurations. These choices must be compared together with the control path and accelerator execution.

## 4.1 Traffic volume and simultaneous connectivity

For fixed traffic, circuit schedule and effective payload rate, reducing exposed interruption shortens the schedule. When dispatch lies on the critical path to token delivery, earlier dispatch completion can reduce time per output token. Computation overlap or slower residual traffic can hide the link-level saving.

Aggregation and placement change which traffic the network serves, and additional ports, links or wavelengths change which peers can be connected simultaneously. Earlier metadata or a usable prediction can lengthen the preparation interval. Comparisons should therefore state which workload and hardware resources are held fixed. Aggregation can spread the cost of a transition over more bytes, but waiting for a larger batch can delay individual tokens. A larger interruption budget can result from serving a larger batch or from slower active service. For a fixed completion deadline, longer active service leaves less time for overhead. Evaluation must follow both the bytes and their arrival and completion times, so that useful amortisation can be distinguished from waiting introduced by the policy.

Additional simultaneous peers can reduce connectivity changes. If a fixed endpoint bandwidth is split among more links, however, each connection receives less bandwidth. Granting every added link the original rate increases the hardware budget. Likewise, an aggregate interface assembled from independently switched ports changes the feasible concurrent peer set, whereas bonded lanes serving the same peer can retain the original schedule. Inverse-rate extrapolation of Section 3.4 therefore requires unchanged demand, mapping, schedule and jointly switched resources.

## 4.2 Control and computation constraints

As exposed reconfiguration overhead falls, control delay, residual traffic or a heavily loaded pair can determine completion instead. A change in optical connectivity does not require a separate accelerator kernel launch. The reconstructed decode schedule uses 19 connectivity states, but routed records can be buffered and executed through grouped general matrix multiplication [54]. Conversely, overly fine decomposition can fragment expert batches and expose fixed execution overheads [55]. Network and compute schedules should therefore be co-optimised.

Control latency and sustained scheduling rate are separate requirements. When future demand is known and receiver settings remain valid, the host can prepare and deliver the schedule in advance for timed execution by the local controller. In the schedule shown in Fig. 3a, the states carry payload for 296–1037 ns at 400 Gb/s per endpoint direction. Rescaling the same calendar to 3.2 Tb/s per endpoint direction gives 37–130 ns of active service per state, before reconfiguration overhead. Even with a preloaded schedule, the fabric needs to execute the changes on that timescale. Software scheduling, controller implementation and receiver recovery need a joint timing measurement.

## 4.3 Scale-up and scale-out performance comparisons

Alternatives include production aggregation-block reconfiguration in Jupiter [56], persistent or workload-optimised topology in TPU v4 and TopoOpt [13], [14], static direct-connect routing in MoX [57], and hybrid service in xSwitch [17]. MixNet and phase-aware systems restrict or time reconfiguration around execution structure [3], [4], [15]. Bandwidth and fan-out also change the value of reconfiguration [5], [12]. An optical design must improve a declared objective against an optimised alternative with matched bandwidth, endpoint connectivity, packet resources and compute assumptions. For the same ready transfers, suppose both a non-blocking packet fabric and the active optical calendar attain the endpoint service lower bound. At 90% payload duty, the optical endpoint needs about 11% higher effective rate to match packet completion time.

In a scale-up case, GPU-to-GPU transfers within the accelerator domain can be fine-grained and tightly coupled to expert execution. A proposed optical fabric must account for the domain’s protocol, high endpoint bandwidth, service latency, ordering and flow control. Receiver recovery and command delay that are small relative to a large cluster transfer may still stall this communication. Static or packet-switched scale-up connectivity is therefore a necessary baseline.

In a scale-out case, comparisons should use the traffic that crosses domain or node interfaces after placement, local forwarding and deduplication. MegaScale-Infer separates attention and expert modules and uses M-to-N communication between the resulting GPU groups [58]. For that layout, the physical dispatch and return matrices must be reconstructed from the group placement and transport. Aggregation can provide longer transmission intervals, but cross-domain decode dispatch and combine can remain latency-sensitive. Scheduling, NIC readiness, congestion control and residual packet traffic all affect completion. Training-phase reconfiguration and decode-time reconfiguration consequently need separate requirements, even on the same scale-out fabric.

## 4.4 Device and transceiver trade-offs

Device choice also depends on loss, radix, power, reliability and control complexity. At 1550 nm, a $4 \times 4$ silicon switch exhibited mean on-chip insertion losses of 1.74 and 3.79 dB and worst-case accumulated crosstalk of −29.1 and −19.4 dB in its microsecond thermo-optic and nanosecond electro-optic modes, respectively [59]. The faster mode increased mean insertion loss by about 2 dB and worsened worst-case accumulated crosstalk by about 10 dB. Path-dependent loss, crosstalk and delay can change which gain, equaliser and sampling settings survive a switch [18], [19], [24], [25]. Receiver-state storage and refresh add further costs [18], [19]. Spare receivers, reference distribution and make-before-break paths must also be counted. A preservation mechanism is useful when its reduction in exposed recovery justifies the resources needed to maintain the state.

# 5 Coordination of system control and link recovery

A system-level controller selects transfers for optical service, prepares connections as information becomes available and checks whether the first valid payload can arrive on time. If the controller learns the physical return endpoints from dispatch in time, it can begin preparing the return connection during expert computation.

Preparation can overlap current traffic when the necessary resources are available. If the receiver needs to acquire an unknown sampling phase, it can start only when the new source’s signal reaches it.

## 5.1 Transition-dependent recovery

Eclipse [60], Adaptive MaxWeight [61] and SPECTRA [62] use reconfiguration-delay parameters to reason about circuit scheduling. Sequence-dependent setup costs are well studied in scheduling theory [63], and Sunflow allows individual circuits to change while charging a uniform switching delay [64]. If measured payload recovery varies predictably with the ordered source/path transition and retained-state context, changing a legal connection order could reduce interruption. A scheduler could use these differences if recovery estimates are available before connection selection. To test whether ordering helps, an experiment can compare legal transition orders for the same demand, with matched dwell times, starting conditions, ending requirements and resources. It should measure the distribution of payload interruption and assess whether any recovery savings outweigh added queueing, calibration and control costs.

Sequence-aware schemes such as Slick [65] and MAESTRO [66] preserve old-path service through ordered or make-before-break reconfiguration. Related experiments demonstrate make-before-break path diversion in a silicon-photonic spatial-and-wavelength-selective fabric [67]. An available switch port or wavelength can provide a spare path for the new connection while the old path stays in service. For MoE, the receiver and protocol on the new path must also be ready when the transfer arrives. Cached clock phase, equaliser settings, amplitude and coherent carrier-frequency estimates have different dependencies and refresh requirements [18], [19], [68], [69]. The controller should use measured state lifetimes to judge whether cached settings will still be valid at the next transfer on the same physical pair, and recovery bounds to assess whether refreshing them is worth the cost.

## 5.2 Control preparation at different timescales

Slow control can configure persistent topology, reserve candidate resources and refresh receiver settings. Faster control can use routing to select a prepared connection and the packed byte counts to set its transmission duration. This division can serve both scale-up and scale-out, but the amount of useful lookahead must be measured separately in each.

Consider the return of expert outputs for combine. Where the return uses the reverse direction of a circuit already established for dispatch, holding that circuit through expert computation can avoid optical actuation for the return. The reverse receiver still needs valid state, and the reservation occupies ports that could otherwise serve other pairs. Loading previously calibrated coefficients into inactive memory may coexist with current traffic. When the required settings are already resident and valid, early information can still help with connection reservation or timed selection. Calibrating a new path may instead require illumination and occupy the receiver. Make-before-break service may require an additional path or receiver. A shared frequency reference can preserve frequency agreement without supplying the sampling phase of an arbitrary source. If the return path changes, its calibration expires or another transfer occupies the needed resource, the controller must revise the plan and account for any wasted preparation.

## 5.3 Runtime and network control interfaces

Computation-topology co-optimisation [14], regional optics [3], transceiver-integrated switching [16] and phase-aware adaptation [4], [15] already coordinate workloads and connectivity. An MoE runtime could build on these approaches by exposing the selected replica, the physical return sender and receiving port once the transport assigns them, and by supplying the packed byte count and source readiness as they become available. The controller should record when it receives the information needed for each action and when the schedule fixes the path and connection order. The link reports measured readiness and recovery.

RADICAL coordinates optical changes with host recovery, buffering packets and retaining routing state [70]. On its 25 Gb/s prototype, a representative optical path has a 10–90% rise time of about 0.33 ms, whereas host-observed reconfiguration takes 0.32–0.38 s, including relocking, notification and controller communication. Although the two intervals use different timing boundaries, recovery beyond the optical device dominated the observed reconfiguration time. The experiment supports host-state continuity under coarse-grained reconfiguration. The measurements in Section 6 test whether receiver state prepared in advance remains valid for MoE combine and improves application completion.

The runtime provides placement, candidate peers, active pairs, byte counts, timing needs and reuse of dispatch metadata. The link provides receiver-setting lifetime, refresh history and measured bounds on $T_{\text{service}}$ and $G_{\text{int}}$. The idle time of a traffic pair must remain distinct from the age of a receiver calibration. These inputs can augment existing runtime and controller interfaces. Before admitting a transfer to optical service at the declared scale-up or scale-out boundary, the controller must check connectivity, interruption overhead, the readiness inequality in Eq. (1) and completion of residual traffic. If a prepared plan expires or a condition fails, packet, static or hybrid service provides a fallback whose cost must also be measured.

## 6 Conclusions and outlook

This perspective connects optical switching, receiver recovery and MoE execution through the timing of valid payload. For circuit changes used to schedule data-centre traffic at ≥100 Gb/s per wavelength or lane, the studies assessed in Section 2.4 do not establish the full payload interruption at the same live protocol endpoint. Figure 3c shows that median budget bounds rise with window size in the reconstructed dispatch traffic. At the same aggregate node rate, Table S2 shows that sharing an endpoint lowers the median budget per charge at the lightest load tested and raises it at both higher loads. In the phase replays, median decode budgets are more than two orders of magnitude below those for prefill and training. For fixed traffic, schedule and payload duty, the budget scales inversely with effective payload rate, while receiver and protocol recovery need not accelerate proportionally. For small decode batches at high rates, these results favour holding circuits across batches when peers recur, aggregating transfers where latency permits or using packet fallback. The larger budgets in the prefill and training replays make these phases better candidates for reconfiguration.

As optical switches become faster, receiver recovery, protocol alignment and system control can dominate the time before valid traffic resumes. In the prototype reported in [71], the optical rise or fall time accounted for about 7% of the 1.6 μs from circuit request to light arrival, an interval that excludes receiver recovery. For planned and unplanned failover, RFC 6414 delimits the loss observation window with the last unimpaired packet on the primary path and the first on the backup path, observed at the Internet Protocol layer [72]. To support comparisons, we use corresponding valid-payload boundaries at the receiving link endpoint and propose reporting $G_{\text{int}}$ and $T_{\text{service}}$, defined in Section 2.1, alongside device switching time. $G_{\text{int}}$ is reported with the matched no-switch reference gap and the excess of $G_{\text{int}}$ over that gap. When connections overlap, the added interruption is reported as zero if valid delivery continues across the transition and the measured gap does not exceed the reference gap by more than measurement uncertainty. A common test should specify the source or path change, the offered traffic, the initial receiver state, the criterion for valid payload and the timestamp reference, and should report the distribution of each interval over repeated events, including its upper tail. The test should check sustained correct delivery over a stated number of subsequent payload units and report loss, duplication and reordering separately. For a shared calendar, only the added time that blocks planned service is charged. This approach would complement component tests such as IEC 61300-3-21 [73]. Once validated across implementations, it could underpin future performance standards that set limits on interruption, setup time and data loss for defined classes of service.

The mismatch between shrinking budgets and receiver recovery motivates preserving valid receiver state and completing preparation before the transfer needs service. For a reconfigured return path, the controller can begin preparing the receiver during expert computation if it learns the physical return endpoints from dispatch in time. Preparation resources and any interference with current traffic determine how much of that opportunity can be realised. The following three controlled measurements test the receiver mechanism, its timing opportunity in MoE execution and its effect on application completion.

1. Measure complete payload recovery. Alternate among real optical sources or paths with payload ready. A minimal configuration switches two transmitters into the same instrumented receiver. Compare retained settings with reacquisition under matched hardware, protocol, path and rate. On a common clock, record command acceptance, device and receiver readiness, and the payload edges defining $G_{\text{int}}$. At a declared interface, such as the decoded medium access control (MAC) receive stream, timestamp byte positions and retain the timestamps only after frame validity checks. Record later client delivery separately. Use the same frame pattern and observation point for the no-switch reference, with power steps, preceding bursts and idle patterns declared. Target at least 100 Gb/s per wavelength, repeat at 200 Gb/s per lane where supported, and include the lower-rate wavelength groups used in scale-up optical interfaces. For bonded or wavelength-multiplexed interfaces, measure the whole lane group [29]. Report $G_{\text{int}}$, $T_{\text{service}}$, matched excess gaps, timestamping method, timestamp resolution and uncertainty, errors, loss, throughput and preservation overhead. Resolution and uncertainty must distinguish the smallest excess gap of interest. If a short equaliser recovery is followed by a dominant protocol restart, the next engineering priority is that restart rather than further equaliser acceleration.

2. Measure timely preparation with valid state. On a common clock, timestamp when the runtime sends notifications about candidate peers, physical return endpoints and final byte counts, and when the controller receives them. Flag missing or invalid notifications. Record transfer direction, physical pairs and their return intervals, source readiness, receiving deadlines, calibration age and refresh history. Compare the same preparation action triggered by the first sufficient early notification and by output readiness. On the same hardware, include resident valid settings maintained by refresh and, where feasible, holding the bidirectional dispatch circuit through expert computation. Account for memory, receiver time, training, port occupancy, refresh costs and unsuccessful preparation. If useful metadata arrives too late or calibrations expire before use, the proposed overlap cannot provide the expected benefit. If valid coefficients are already resident and selection is cheap, extra dispatch-triggered loading should offer little improvement.

3. Measure the effect on application completion. Continue the same timeline through arrival, buffering, coalescing, expert computation, combine and residual traffic. Compare the optical fabric with and without the preservation/preparation mechanism, and with capable static, packet-switched or hybrid alternatives at matched declared resources. Keep the workload and architecture-independent compute assumptions common, and allow comparable placement and transport optimisation in the alternatives. Repeat the comparison across expert-parallel group sizes, recording the number of active physical pairs and control overhead at each size. Measure time to first token and time per output token for inference, and training-step completion time, alongside the intermediate events needed to explain these outcomes. Supplementary Note 4 gives a simulated example in which earlier service on some paths leaves the window completion time unchanged. A network saving supports the proposed direction only if it survives control, endpoint readiness and computation dependencies. If a slow expert, fragmented batch or residual packet path determines completion, improved optical recovery cannot by itself show application benefit.

Physical traffic determines which optical circuits are needed. Scheduling those circuits also requires knowing which receiver settings remain valid across a change and when MoE execution needs valid payload to resume.

## Data availability

The DeepSeek-R1-AWQ, Kimi-K2-Thinking and Qwen3-235B expert-selection traces were obtained from the dataset [48]. The fixed DeepSeek-R1-AWQ window uses dataset revision 27febb7.

The FLAME-MoE traces [50], the released OLMoE-1B-7B checkpoint [51], the DeepSeek GPU profiles [52] and the ATLAHS training traces [53] are publicly available.

## Code availability

The code used for MoE traffic reconstruction, circuit scheduling, simulations and numerical analysis is available from the corresponding authors upon reasonable request.

## Acknowledgements

This work was funded by UK Research and Innovation’s Engineering and Physical Sciences Research Council, project QUDOS (EP/T028475/1), and by the European Union’s Horizon Europe Research and Innovation Programme, project PUNCH (101070560).

## Conflict of interest

The authors declare no competing interests.

# Supplementary Information

# How Mixture-of-Experts (MoE) Workloads Shape Reconfiguration Timing in Optical Interconnects

**Fangxiao Dong,[1,2] Tongyun Li,[1] Aakash Patel,[3] Robert Kleijnen,[3] Lingzhi Luo,[1,4] Joshua Klein,[3] James Myers,[2] Chen Li,[5] Hailing Liu,[5] Xin Zhang,[6] Ian White,[7] Richard Penty,[1] Keren Bergman,[8,*] and Qixiang Cheng[1,4,*]**

*[1]Department of Engineering, University of Cambridge, Cambridge CB3 0FA, UK*
*[2]imec, 20 Station Road, Cambridge CB1 2JD, UK*
*[3]imec, Kapeldreef 75, 3001 Leuven, Belgium*
*[4]GlitterinTech Limited, Xuzhou, China*
*[5]IEIT SYSTEMS (Beijing) Co., Ltd., Beijing 100095, China*
*[6]IEIT SYSTEMS Co., Ltd., Jinan 250101, China*
*[7]University of Bath, Bath BA2 7AY, UK*
*[8]Department of Electrical Engineering, Columbia University, New York, NY 10027, USA*
**bergman@ee.columbia.edu, qc223@cam.ac.uk*

Supplementary Notes 1–5 give the methods for the decode reconstructions, the measurement boundaries in Table I and Fig. 2, the receiver-state calculations, the packet and fluid replays, and the phase analysis in Fig. 4.

## Supplementary Note 1. Reconstructed decode traffic and interruption budget

### Fixed decode window and traffic selection

The fixed example in Fig. 3a uses one sampled decode step at layer 30 from each of 128 distinct DeepSeek-R1-AWQ requests [48]. We sort valid requests by file path and assign each request to the source rank given by its index modulo 256. With zero-based indexing, expert $e$ resides on rank $e$ and node $k$ holds ranks $8k$ to $8k + 7$. Figure 3a numbers nodes and states from 1. Each expert selection contributes a 7408 B dispatch record before wire overhead, using the legacy low-latency DeepEP format [21]. The record contains 7168 B of 8-bit floating-point (FP8) activations, 224 B of scales and a 16 B header. We keep records for different experts separate in cross-node transfers. We select whole directed pairs by maximum-weight bipartite b-matching, with pair weights equal to bytes. The smallest cap on source and destination degree that retains at least 95% of crossing bytes is 19. Table S1 gives the traffic counts.

**Table S1 Traffic accounting for the fixed decode window**

| Quantity | Value |
| --- | ---: |
| System-wide tokens | 128 |
| Expert records before local exclusion | 1024 |
| Local records | 26 |
| Crossing records | 998 |
| Crossing bytes | 7,393,184 B |
| Selected crossing records | 949 |
| Selected crossing bytes | 7,030,192 B |
| Selected fraction of crossing bytes | 7,030,192 / 7,393,184 = 95.1% |
| Selected directed pairs | 520 |
| Maximum selected outgoing / incoming support degree | 19 / 19 |
| Maximum selected source / destination load | 67 / 44 records |
| Maximum full source / destination load | 78 / 48 records |

### Matching schedule and interruption budget

Bipartite edge colouring attains the minimum of 19 states, with each selected pair served in one state. Each state lasts as long as its longest concurrent transfer. Let $q_m$ be the number of records in that transfer in state $m$, $b$ the record size in bytes, and $R$ the effective payload rate in bits per second per endpoint direction. The total active transmission time is

$$T_0 = \frac{8b}{R} \sum_m q_m \tag{S1}$$

The 19 state durations sum to the lower bound of 67 record times set by the busiest source. At 400 Gb/s per endpoint direction, a 7408 B record takes 148.16 ns, so $T_0 = 67 \times 148.16$ ns $\approx 9.93$ μs. At a reference payload duty $\eta$, the total interruption budget $T_0(1/\eta - 1)$ is shared across $K_c$ charged events:

$$\text{Mean interruption budget per charge} = \frac{T_0(1/\eta - 1)}{K_c} \tag{S2}$$

We count each state change and initial setup when it delays service. The delay for each event is the extra time that blocks scheduled service relative to a matched no-switch reference. When recovery overlaps across links, we count its effect on the common schedule once. For this reconstructed window at 400 Gb/s, a reference payload duty of 90% gives a mean budget of 58.05 ns across initial setup and 18 state changes. Completing setup before the window leaves the same total budget for those 18 changes, or 61.28 ns per change. At the same rate and duty, with initial setup included, the median lower and upper budget bounds for the 58 reconstructed 128-token windows in Fig. 3c are 50.2 and 51.7 ns.

To test source-assignment sensitivity, we randomly reassigned the same 128 tokens 200 times with four tokens per node, keeping the expert selections and 95% crossing-byte target fixed. The median maximum endpoint load was 44 records, compared with 67 under the original assignment. At 400 Gb/s and 90% duty, the median budget is bounded by 38.12 ns from endpoint loads and 40.72 ns from feasible schedules. This comparison assumes costless reassignment.

## Window size and endpoint granularity

Figure 3c uses 58 windows per size, one per MoE layer, with the same mapping and 95% crossing-byte target. At the minimum state count, the busiest endpoint’s service time gives a lower bound on active transmission time, replaced by a tighter OR-Tools CP-SAT bound when available. The active transmission time of a feasible schedule gives the upper bound. Equation (S2) converts each window’s bounds to budgets before taking medians.

Table S2 compares one optical endpoint per rank with one per node at the same 3.2 Tb/s aggregate rate per node per direction. Both layouts serve the same cross-node records in 174 windows per load, three from each of the 58 MoE layers. Placement is fixed, local aggregation is assumed costless and all records are ready at the start. Feasible schedules use successive matchings that cover the endpoints of maximum remaining degree. For each integer load threshold, the maximum degree among pairs at or above that threshold bounds the number of states that must last at least that long. Summing these degrees gives the threshold lower bound on total dwell. We calculate the interruption budget from each feasible schedule at 90% payload duty and charge for initial setup. Table S2 reports medians across windows at each load. The budget bounds show that sharing lowers the budget in all 174 windows at 0.5 tokens per rank and raises it in all 174 at 128 tokens per rank. At 4 tokens per rank, the budget rises in 173 windows and falls in one.

**Table S2 Endpoint granularity at fixed node rate**

| Mean tokens per rank | Endpoints per node | Minimum states (median) | Feasible active service (μs, median) | Feasible mean budget per charge (ns, median) |
| --- | ---: | ---: | ---: | ---: |
| 0.5 | 8 × 400 Gb/s | 18 | 2.67 | 16.5 |
| 0.5 | 1 × 3.2 Tb/s | 26 | 1.11 | 4.8 |
| 4 | 8 × 400 Gb/s | 108 | 20.67 | 21.6 |
| 4 | 1 × 3.2 Tb/s | 31 | 7.29 | 26.1 |
| 128 | 8 × 400 Gb/s | 248 | 633.53 | 283.8 |
| 128 | 1 × 3.2 Tb/s | 31 | 228.90 | 820.4 |

## Residual traffic

Table S3 compares independent and shared capacity for the 49 omitted records, which are ready at schedule start and use a non-blocking fluid packet fabric. The reference charges 58.05 ns for initial setup and each of the 18 state changes. The comparison charges only for initial setup. On an independent path, the busiest residual sender needs 13.038 μs at 50 Gb/s or 6.519 μs at 100 Gb/s to send its 11 records. With shared capacity, residual traffic uses spare transmit and receive capacity, including optical gaps. At the 100 Gb/s packet cap, both calendars attain the busiest sender’s combined optical and residual service bound of 16.446 μs.

**Table S3 Completion time for all cross-node traffic**

| Packet capacity per endpoint direction | Reference completion (μs) | Later change overhead set to zero (μs) |
| --- | ---: | ---: |
| Independent 50 Gb/s | 13.038 | 13.038 |
| Independent 100 Gb/s | 11.030 | 9.985 |
| 100 Gb/s cap within shared 400 Gb/s | 16.446 | 16.446 |

## Supplementary Note 2. Source boundaries for Table I and Fig. 2

The assessed studies in Table I were identified through targeted searches on optical circuit switching, optical protection switching and burst-mode reception and through cited references. The high-rate comparison uses a threshold of 100 Gb/s per wavelength or lane. Combining wavelengths increases fibre throughput without shortening the symbol interval on each channel, as illustrated by the 10 Gb/s wavelengths in Mordia [31]. We record each study’s rate basis, physical transition, receiver processing mode and timing events. Table S4 traces each interval in Fig. 2 to its reported measurement boundary, including selected lower-rate results.

**Table S4 Measurement boundaries of the intervals in Fig. 2**

| Study and reference | Figure interval | Native rate or configuration | Reported event boundary and processing |
| --- | --- | --- | --- |
| Sirius [2] | 527 / 912 ps | Custom tunable laser | Worst-case optical turn-on and turn-off times of the laser’s SOA wavelength selectors, respectively. |
| RotorNet [27] | Best <0.5 μs, worst 7 μs | Rotor fabric | Device/path reconfiguration. Receiver recovery is reported separately. |
| State-handled SOA link [1] | 3.1 ns, ≤6.206 ns, approximately 970 ns | 10.3125 Gb/s NRZ | Link recovery in three separate modes: distributed timing with transition filling, distributed timing alone over short gaps, and no distributed timing. |
| Switched burst link [30] | 31 ns | 25 Gb/s receiver | From the receiver’s START trigger to its lock-completion signal in the separate 25 Gb/s characterisation cited in [30]. |
| Tunable coherent receiver [33] | <410 ns | 112 Gb/s DP-QPSK | LO switching start through blanking and CMA convergence, evaluated with captured waveforms and offline MATLAB DSP. |
| Transmitter-aware FFE [35] | <4.5 ns | 100 Gb/s gross PAM4 | FFE convergence with controller-supplied transmitter-specific coefficients, evaluated on captured waveforms with offline DSP. Without them, convergence took 3196–4768 symbols (64–95 ns). |
| RotorNet [27] | <20 μs / 30–40 μs | 10 / 25 Gb/s | Commercial optical module locking under an emulated switch event. |
| Sirius [2] | 3.84 ns | 50 Gb/s PAM4 | Configured interval covering wavelength tuning and the cell preamble. Receiver evaluation uses offline DSP [28]. |
| Switched burst link [30] | <90 / <60 ns | 12.5 / 20 Gb/s | Scheduled interval between test payloads, verified by FPGA frame synchronisation and bit-error testing. |
| Co-designed Ethernet [20] | Approximately 440 ns | 25 Gb/s | Source-defined switched-link recovery with co-designed clock adjustment and optical-packet protocol. |
| Mordia [31] | 11.55 ± 2.36 μs | 10 Gb/s Ethernet | Mean ± standard deviation of the frame delivery gap inferred from merged receiver traces. |
| OIF protection [44] | 8.5–16.6 ms, range of configuration means | 100GBASE-ZR / 800ZR | Frame-loss duration at the receiving Ethernet tester, averaged over ten path changes per configuration. The report does not specify the tester’s start and stop events. |
| 7424 × 7424 OCS [34] | 1.4 μs | 128 Gb/s DP-QPSK | Start of control to 90% of final Q-factor after path and wavelength switching, evaluated with offline DSP. |

| Study and reference | Figure interval | Native rate or configuration | Reported event boundary and processing |
| --- | --- | --- | --- |
| Silicon-photonic OCS [36] | Approximately 55 ns | 128 Gb/s DP-QPSK | Q-factor response to simultaneous port and wavelength switching, evaluated offline with a fixed LO and trained DSP settings. |
| Tunable laser [37] | <3 ns | 128 Gb/s gross DP-QPSK | Pre-FEC BER above the FEC threshold during transmitter wavelength switching, accumulated over about 3000 slots with a frozen equaliser in an offline back-to-back test. Excludes the 3.5 ns per-slot channel-estimation header. |
| MixNet [3] | 41–47 ms | 100 Gb/s per NIC link | Controller-issued reconfiguration through OCS completion, spanning 1, 4 and 16 reconfigured pairs. |
| MixNet [3] | Approximately 5.7 s | 100 Gb/s per NIC link | OCS completion to NIC activation. NIC rate is not a per-wavelength experimental rate. |

Mordia infers the frame delivery gap from missing sequence numbers in traces merged across receiving hosts, with 67.2 ns resolution [31]. Establishing the full payload interruption defined in Section 2.1 requires both valid-payload edges at the same live receive interface. The SOA study separately reports 43.4 ns for switching and control [1]. MixNet’s prototype training comparison excludes NIC activation [3].

## Supplementary Note 3. Supporting receiver-state calculations

For the 100 m single-mode path in [25], with 16.5 $\text{ps nm}^{-1}\text{ km}^{-1}$ dispersion, the 4.6 nm wavelength change gives a sampling shift of $16.5 \times 4.6 \times 0.1 = 7.59$ ps, exceeding the measured ±3.7 ps tolerance at 51.2 GBd. The measured tolerance is about ±0.19 unit intervals. For alignment-marker observation in 400GBASE-R, one marker period spans 8192 FEC codewords of 5440 bits in IEEE 802.3 Clause 119 [22]. Dividing by the 425 Gb/s aggregate coded rate gives 104.86 μs.

For the cached-phase calculation, the counter-propagating 2 km clock and data paths give an effective length of 4 km. A thermal delay coefficient of 40.6 $\text{ps km}^{-1}\text{ K}^{-1}$ and a temperature slew of 0.11 $\text{K s}^{-1}$ give 17.9 $\text{ps s}^{-1}$ of drift, close to the measured 16 $\text{ps s}^{-1}$. The refresh slope of 27 Hz per $\text{K s}^{-1}$ measured in [18] gives 0.81 Hz at the estimated rack temperature slew of 0.03 $\text{K s}^{-1}$, consistent with the 1 Hz update rate reported as sufficient under those conditions.

## Supplementary Note 4. Return preparation and completion in packet-level and fluid replays

The packet-level replay covers one decode layer on 128 GPUs across 16 nodes, with two requests per GPU and two microbatches. Each node has six optical and two electrical ports at 800 Gb/s. The optical schedule reserves a 100 ns guard. On one reconfigured combine path, the first packet was ready at the sending NIC about 11 μs before it arrived. If the controller knew the physical return path when the corresponding dispatch was submitted, it would have about 94 μs until the same arrival. This interval is an upper bound on the time available for preparation, including control and validation. The scheduled receive slot opened at first packet arrival, leaving no earlier receiver training time within that slot.

Reusing the guard for outgoing traffic or holding one bidirectional circuit with packet fallback advances some packets. Both variants and the original hybrid schedule finish the window in 347.5 μs. The fully packet-switched configuration uses eight electrical ports per node at the same per-port rate and finishes in 339.4 μs. In a separate fluid replay, setting cross-node NIC service times to zero shortens window completion by 2.38%. The replay retains computation, transport dependencies and intra-node service.

## Supplementary Note 5. Phase reconstructions and communication timing in Fig. 4

### Interruption budgets

Figure 4a uses DeepSeek-R1-AWQ (R1), Kimi-K2-Thinking (Kimi) and Qwen3-235B (Qwen) routing traces [48] with the serving layouts in Section 3.5 [49]. Each GPU interface has its own optical endpoint. Decode sends records directly to expert GPUs. Prefill forwards one copy per token to the GPU with the same local index on each selected remote node, following the node-forwarding scheme described for DeepSeek-V3 [45]. Placement is calibrated on routing samples separate from the evaluation windows. In each layer, extra slots go one at a time to the expert with the most calibration selections per existing copy, and dispatch prefers a copy on the source node.

Prefill adds slots equal to 12.5% of each model’s routed experts. R1 keeps its expert groups intact and replicates experts within each group’s node. Kimi and Qwen balance slots and load across nodes, with at most one copy of each expert per node. Figure 4a uses 61 tokens per GPU in all decode replays, based on the mean load of an earlier R1 reconstruction with 17,626 requests across 144 GPUs and two microbatches. At EP144, three routed-expert slots per GPU are the smallest uniform allocation that can hold Kimi-K2’s 384 routed experts. Decode uses six evaluation windows per model. Prefill uses two each for R1 and Qwen and six for Kimi. Each window is evaluated at three layers, and Kimi and Qwen reuse held-out prompt positions to fill their prefill windows.

The training replay maps FLAME-MoE routes [50] and routes obtained from the released OLMoE checkpoint [51] onto one DeepSeek-V3 EP64 group [45]. Training uses the same node-forwarding rule as prefill. It retains their expert selections without imposing DeepSeek-V3’s four-node routing limit. The 18 FLAME-MoE calls and 32 OLMoE calls reuse forward expert assignments for gradient dispatch. Replay activations use FP8 for R1 and Qwen and bfloat16 (BF16) for Kimi and training, at each model’s native width. Record sizes for R1, Kimi and Qwen are 7408, 14,352 and 4240 B in decode, and 7472, 14,416 and 4304 B in prefill. Training forward records are 4160 B for FLAME-MoE and 4176 B for OLMoE. Both use 4112 B gradient records.

Each call uses a feasible matching schedule. Decode charges 136 states for the eight GPUs in each of 17 remote nodes. With node forwarding, prefill and training charge three and seven states, respectively. Equation (S2) gives each call’s mean interruption budget per charge, with initial setup charged. Figure 4a reports the median across calls. The budget covers cross-node service and excludes intra-node forwarding time.

### Preset rotation

The preset order cycles through remote node offsets and, in decode, GPU offsets within each node. We report the median relative increase in active dispatch time over feasible schedules built from each call’s traffic matrix. The comparison uses one R1 call per MoE layer for each of decode and prefill (58 calls each) and 18 FLAME-MoE forward calls. R1 decode uses two routed-expert slots per GPU in this comparison, matching the routed-expert count in the deployment described in [49].

### Communication timing

Figure 4b measures the interval from routing kernel completion to the start of the matched communication operation. The DeepSeek profiles use balanced routing at EP128, EP32 and EP64 for decode, prefill and training forward, respectively [52]. The DeepSeek training profile omits pipeline-parallel communication [52]. The timing analysis covers 116 matched routing events each for decode and prefill and four for training forward. For training forward, the second combine after dispatch corresponds to the forward microbatch. Its notification kernel marks the start when present. In the separate ATLAHS 8×13B run [53], we pair forward routing completion with gradient AllGather start for the same layer and microbatch, using the non-interleaved one-forward, one-backward (1F1B) order and reverse layer order in backward. The 5120 pairs span four pipeline stages in the two steps immediately after warm-up. The median is 493 ms and the observed range is 9.85 ms to 1.95 s.

## References

References retain the numbering of the main article.